\documentclass[11pt]{article}

\usepackage[letterpaper,margin=1in]{geometry}
\usepackage[T1]{fontenc}
\usepackage{lmodern,microtype,amsmath,amssymb,amsthm,mathtools}
\usepackage{xcolor}
\usepackage{tikz}
\usetikzlibrary{decorations.pathreplacing,fit}
\definecolor{linkblue}{RGB}{25,75,130}
\usepackage[hidelinks,
  pdftitle={A Superquadratic Quantum Speedup in the Random Oracle Model}]{hyperref}
\usepackage[capitalize,nameinlink]{cleveref}
\AddToHook{cmd/appendix/before}{\crefalias{section}{appendix}}
\usepackage[font=small]{caption}
\usepackage{framed}

\newtheorem{theorem}{Theorem}[section]
\newtheorem{lemma}[theorem]{Lemma}
\newtheorem{proposition}[theorem]{Proposition}
\newtheorem{corollary}[theorem]{Corollary}
\theoremstyle{definition}
\newtheorem{definition}[theorem]{Definition}
\crefname{lemma}{Lemma}{Lemmas}
\crefname{proposition}{Proposition}{Propositions}
\crefname{definition}{Definition}{Definitions}
\crefname{corollary}{Corollary}{Corollaries}

\newcommand{\E}{\mathbb E}
\newcommand{\ind}{\mathbf 1}
\newcommand{\ket}[1]{\lvert #1\rangle}
\DeclareMathOperator{\dist}{dist}
\DeclarePairedDelimiter{\ceil}{\lceil}{\rceil}

\newcommand{\bibdoi}[1]{\mbox{\href{https://doi.org/#1}{doi:\nolinkurl{#1}}}}
\allowdisplaybreaks[1]
\newcommand{\mathsc}[1]{\text{\normalfont\scshape #1}}
\title{A Superquadratic Quantum Speedup\\in the Random Oracle Model}
\author{Andrew M.~Childs and Amin Shiraz Gilani \\[4pt]
    \footnotesize Department of Computer Science, Institute for Advanced Computer Studies, and \\[-2pt]
    \footnotesize Joint Center for Quantum Information and Computer Science, University of Maryland
}
\date{}
\begin{document}
\maketitle

\begin{abstract}
We study classical simulation of quantum query algorithms in the random oracle model, where the input is a uniformly random bit string. Aaronson and Ambainis conjectured that such a simulation is possible on most inputs with only polynomial query overhead.
Their conjecture has since been proved, leaving open the question of how large a polynomial speedup is possible.
The \mathsc{tribes} function gives a quadratic separation between quantum and classical query complexity in this setting. Do $O(T^2)$ classical queries always suffice to simulate a $T$-query quantum algorithm?

We show that classical simulation can require $\Omega(T^{2+\delta})$ queries in expectation for an absolute constant $\delta>0$. This holds for any fixed additive error below $1/2$ and any fixed success probability above $1/2$. The same lower bound holds for evaluating a Boolean function with any fixed advantage over random guessing, even when the quantum algorithm succeeds with probability arbitrarily close to $1$. We also show that, for suitable fixed error parameters, the optimal separation exponent is the same for classical simulation, evaluation of Boolean functions on most inputs, and evaluation of partial Boolean functions defined on a constant fraction of inputs.
\end{abstract}

\vfill

\begin{framed}{\noindent\small \textbf{AI statement.} ~
The results of this paper were obtained with significant input from LLMs. We asked GPT Astra~6 whether a superquadratic quantum speedup is possible in the random oracle model, and it found a construction achieving such a speedup. We studied the construction to understand why the separation is superquadratic. We then shared our intuition with GPT Astra~6.2 and asked it to help us simplify the construction, even at the cost of a smaller separation exponent, provided the exponent remained greater than $2$. With its help, we simplified the construction as much as possible and arrived at the version presented in this paper. We also used GPT Astra~6.2, GPT Astra~6.3, and Claude Opus 5.5 to help with the exposition and proofreading. The authors take sole responsibility for the correctness and clarity of this work.

}
\end{framed}

\clearpage

\section{Introduction}
\label{sec:intro}

A central goal of quantum computing is to understand the origins and limitations of quantum speedups. Many quantum algorithms exploit a promise about the structure of the input. In period finding, for example, the input encodes a periodic function~\cite{Sho97}. However, even when the input bits are independent and uniformly random, the Boolean function we wish to evaluate can itself have considerable structure. How large a quantum speedup can this structure alone yield?

We study this question in the query model, where the cost of an algorithm is the number of queries it makes to its input. A classical algorithm reads one bit per query, whereas a quantum algorithm can query the input in a superposition of positions.

A speedup in the worst case may disappear if we allow algorithms to err on a small fraction of inputs. For example, Grover's algorithm~\cite{Gro96} gives a quadratic speedup for deciding whether an $N$-bit string contains a $1$ when we require bounded error on every input. On a uniformly random input, however, always answering $1$ succeeds with probability $1-2^{-N}$ without a single query.

To study speedups that persist on typical inputs, we take $x$ to be uniform on $\{0,1\}^N$ and view it as the truth table of a random oracle with $N$ possible inputs and a single output bit. Random oracles also arise in cryptography, where they model idealized hash functions~\cite{BR93}.

To bound the quantum speedup for an arbitrary Boolean function of $x$, we ask how many classical queries suffice to simulate an arbitrary quantum algorithm on the same input. Let $p_{\mathcal A}(x)$ denote the acceptance probability of a quantum algorithm $\mathcal A$ on input $x$. In \emph{classical simulation}, the simulator knows $\mathcal A$ and queries bits of $x$ to estimate $p_{\mathcal A}(x)$. We require additive error at most $\tau$ with probability at least $1-\eta$ over $x$ and the simulator's private randomness. If $\mathcal A$ computes a Boolean function with small error on input $x$, then $p_{\mathcal A}(x)$ is close to the correct bit, so rounding a sufficiently accurate estimate recovers that bit.

How much does the simulator gain from private randomness when the input is uniformly random? For any fixed input distribution, the success probability of a randomized algorithm is an average over its random bits. We can therefore fix these bits without decreasing the success probability or increasing the maximum number of queries. It follows that, for a fixed query bound, deterministic and randomized classical algorithms have the same optimal success probability whether the goal is to evaluate a Boolean function or to simulate a quantum algorithm.

Aaronson and Ambainis~\cite[Conjecture~1.5]{AA14} conjectured that a deterministic classical algorithm can simulate any $T$-query quantum algorithm using $\operatorname{poly}(T,1/\tau,1/\eta)$ queries. They reduced this problem to the influence conjecture for bounded polynomials~\cite[Conjecture~1.7 and Theorem~3.3]{AA14}, which Turturean~\cite{Tur26} subsequently proved.

For fixed $\tau,\eta\in(0,1/2)$, what is the optimal exponent of $T$ in such a simulation? Combining a result of Huffstutler, Miloschewsky, and Podder~\cite[Theorem~2]{HMP26} with the reduction of Aaronson and Ambainis~\cite[Theorem~7.3]{AA14} gives an upper bound of $O(T^6)$ classical queries. Anthropic~\cite[Theorem~1.1]{Ant26} recently improved this bound to $O(T^5)$.

To see why the exponent must be at least $2$, let us return to the search problem. Searching for a single $1$ is easy on a random input because almost every string contains one. By searching instead for an entire block of $1$s, we can make the two answers nearly equally likely. The \mathsc{tribes} function of Ben-Or and Linial~\cite{BL85} partitions its input into $n$ disjoint blocks of $m$ bits each and outputs $1$ if some block consists entirely of $1$s. Each block has this property with probability $2^{-m}$. We choose $n$ so that the probability of output $0$, namely $(1-2^{-m})^n$, tends to $1/2$ as $m$ grows.

If a query revealed an entire block, Grover's algorithm~\cite{Gro96} would use $O(\sqrt n)$ queries, which is optimal in the worst case by the hybrid argument of Bennett et al.~\cite{BBBV97}. As we show in \cref{sec:main}, even with access only to individual bits, $O(\sqrt n)$ quantum queries suffice to evaluate the \mathsc{tribes} function with small error on most inputs. A randomized classical algorithm needs $\Omega(n)$ queries in expectation to achieve any fixed advantage over random guessing.

The rounding argument above thus gives an $\Omega(T^2)$ lower bound for classical simulation. Can a quantum algorithm achieve a superquadratic speedup in the random oracle model?

\subsection{Our results}

We answer this question affirmatively even when the quantum algorithm must succeed with probability arbitrarily close to $1$ and the classical algorithm need only achieve a fixed advantage over random guessing.

\begin{theorem}[Function evaluation]\label{thm:main}
There is an absolute constant $\delta>0$ with the following property. For all fixed $0<\gamma,\varepsilon<1/2$ and all sufficiently large $T$, there are a Boolean function $f\colon\{0,1\}^N\to\{0,1\}$ and a quantum algorithm $\mathcal A$ making at most $T$ queries on every input such that $\Pr_X[|p_{\mathcal A}(X)-f(X)|\le\varepsilon]\ge 1-\varepsilon$.
Furthermore, every randomized algorithm that outputs $f(X)$ with probability at least $1/2+\gamma$ makes $\Omega(T^{2+\delta})$ queries in expectation over $X$ and its private randomness. The implicit constant may depend on $\gamma$ and $\varepsilon$.
\end{theorem}

The quantum algorithm in \cref{thm:main} computes $f(X)$ with probability at least $(1-\varepsilon)^2$. The rounding argument of Aaronson and Ambainis~\cite[Corollary~3.4]{AA14} now turns the lower bound for evaluation into a lower bound for classical simulation.

\begin{corollary}[Classical simulation]\label[corollary]{cor:simulation}
Fix $0<\tau,\eta<1/2$. For all sufficiently large $T$, there is a quantum algorithm $\mathcal A$ using at most $T$ queries such that every randomized classical simulator estimating $p_{\mathcal A}(X)$ to within additive error $\tau$ with failure probability at most $\eta$ makes $\Omega(T^{2+\delta})$ queries in expectation, where $\delta$ is the constant of \cref{thm:main}.
\end{corollary}

\begin{proof}
Apply \cref{thm:main} with $\varepsilon>0$ small enough that $\tau+\varepsilon<1/2$ and $\gamma=1/2-\eta-\varepsilon>0$. By a union bound, the estimate is within $\tau+\varepsilon$ of $f(X)$ with probability at least $1-\eta-\varepsilon=1/2+\gamma$, so rounding it gives the correct bit with at least this probability and uses no additional queries.
\end{proof}

\paragraph{Equivalent formulations.}
The proof of \cref{cor:simulation} uses the fact that the acceptance probability of our quantum algorithm is close to either $0$ or $1$ on most inputs. Could simulating an arbitrary quantum algorithm give a larger separation?

We can also ask how the separation changes if we require the quantum algorithm to succeed on every input in a specified domain. If we restrict $f$ in \cref{thm:main} to the inputs on which $\mathcal A$ has small error, we obtain a partial Boolean function that $\mathcal A$ computes with bounded error on every input in its domain.

We are thus led to compare three problems under the uniform distribution.

\begin{enumerate}
\setlength{\itemsep}{2pt}
\setlength{\parskip}{0pt}
\item \textbf{Evaluation of partial Boolean functions.} The domain contains at least a fixed positive fraction of all inputs, and the quantum algorithm has bounded error on every input in the domain. On a uniformly random input from the domain, the classical algorithm must compute the function with a constant advantage over random guessing.
\item \textbf{Evaluation on most inputs.} The function is defined on every input. As in \cref{thm:main}, the quantum algorithm has small error on most inputs, and the classical algorithm must compute the function with a constant advantage over random guessing.
\item \textbf{Classical simulation.} As in \cref{cor:simulation}, the classical algorithm must estimate the acceptance probability of a given quantum algorithm on the same random input.
\end{enumerate}
We give precise definitions in \cref{def:formulations} in \cref{app:equiv}.

Aaronson and Ambainis~\cite[Theorem~7.3]{AA14} showed that the first problem admits a polynomial query bound if and only if the third does. We strengthen this equivalence in \cref{thm:equiv} by showing that all three problems have the same optimal separation exponent.

The reductions increase both query bounds by at most constant factors for any fixed choice of parameters in \cref{def:formulations}. They may change the function and the input length, so the equality concerns the largest separation attainable in each formulation.

\subsection{Technical overview}

\paragraph{How can we improve on the \mathsc{tribes} function?}
To prove \cref{thm:main}, we first modify the \mathsc{tribes} function and then compose the resulting function with itself.

Recall that the \mathsc{tribes} function partitions its input into $n$ disjoint groups of $m$ bits each, which we call \emph{blocks}. It outputs $1$ if some block consists entirely of $1$s. One might hope to obtain a larger separation by making the blocks longer. However, a single $0$ suffices to rule out a block, so a classical algorithm that stops at the first $0$ uses only $1+1/2+\cdots+1/2^{m-1}<2$ queries in expectation per block on a uniform input, regardless of $m$.

Can we make it harder to rule out a block while retaining the $O(\sqrt n)$ quantum upper bound? We fix a set $C\subseteq\{0,1\}^m$ known to both algorithms. Our \emph{gate} is the Boolean function $g$ that outputs $1$ if at least one of the $n$ blocks belongs to $C$. An algorithm rules out a block once the answers it has seen in that block exclude every string in $C$.

As in the \mathsc{tribes} function, we want the two outputs to be nearly equally likely. A uniform block belongs to $C$ with probability $p=|C|2^{-m}$, and the gate outputs $0$ precisely when all $n$ blocks lie outside $C$. We therefore choose $n$ so that $(1-p)^n$ is close to $1/2$, which gives $n=\Theta(1/p)$. The choice of $C$ must meet two requirements. We want enough strings in $C$ that a few classical queries reveal very little about membership, yet few enough that the quantum query bound remains $O(\sqrt n)$. We will see that $m$ strings suffice for both purposes.

\paragraph{Why do we use composition?}
With $|C|=m$, we have $n=\Theta(2^m/m)$ and hence $m=\Theta(\log n)$. A classical algorithm can always read all $mn=O(n\log n)$ input bits. Thus, with our $O(\sqrt n)$ quantum upper bound, even the strongest possible classical lower bound for a single gate would improve on a quadratic separation by at most a logarithmic factor. By composing the gate with itself, we can turn a constant-factor improvement at each level into an improvement in the exponent.

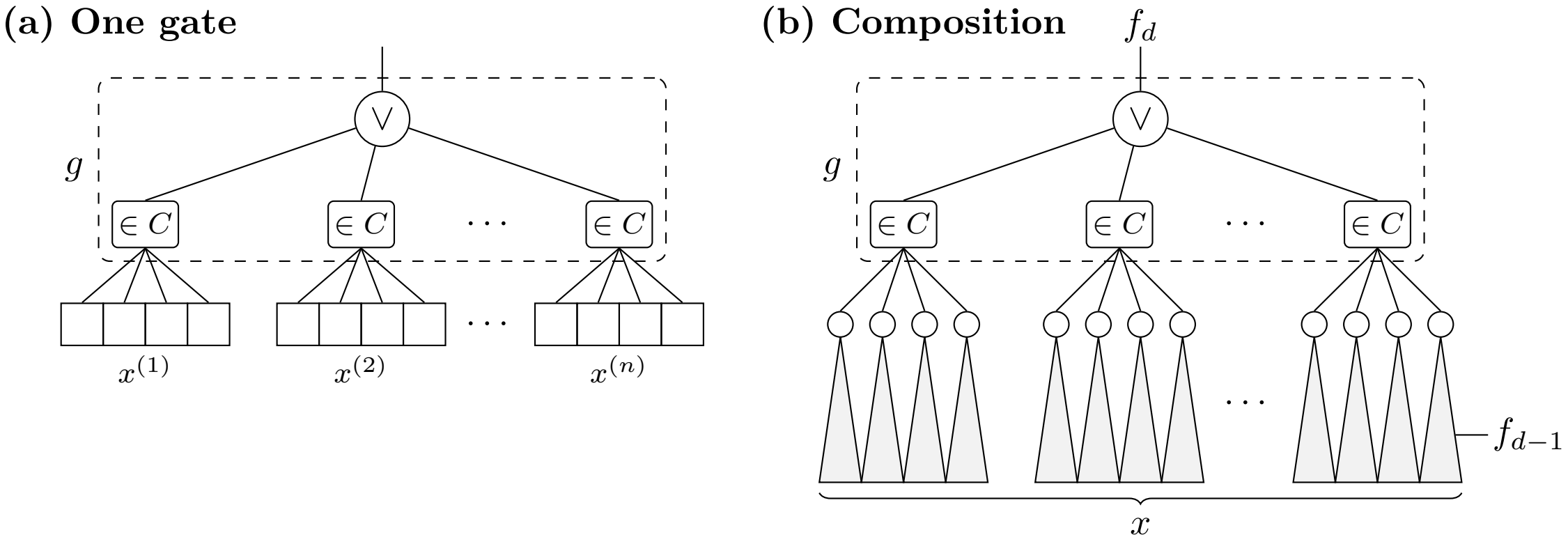
\begin{figure}[!htb]
\centering
\begin{tikzpicture}[
  font=\small,
  bit/.style={draw, minimum size=4mm, inner sep=0pt},
  child/.style={draw, circle, fill=white, inner sep=0pt, minimum size=2.4mm},
  test/.style={draw, rounded corners=1.5pt, inner sep=1.6pt, minimum height=4.4mm, font=\scriptsize},
  orgate/.style={draw, circle, inner sep=0pt, minimum size=5.2mm},
  gatebox/.style={draw, dashed, rounded corners=3pt, inner sep=3.5pt},
  wire/.style={line width=0.4pt},
  panel/.style={font=\small\bfseries, anchor=north west},
]
\foreach \x/\j in {0/1,2.05/2,4.5/n} {
  \foreach \i in {1,...,4}
    \node[bit] (a\j-\i) at ({\x+0.4*(\i-1)},0) {};
  \node[test] (ta\j) at ({\x+0.6},0.95) {$\in C$};
  \foreach \i in {1,...,4}
    \draw[wire] (a\j-\i.north) -- (ta\j.south);
  \node[font=\scriptsize] at ({\x+0.6},-0.42) {$x^{(\j)}$};
}
\node at (3.875,0) {$\cdots$};
\node at (3.875,0.95) {$\cdots$};
\node[orgate] (ora) at (2.85,1.95) {$\lor$};
\foreach \j in {1,2,n}
  \draw[wire] (ta\j.north) -- (ora);
\node[gatebox, fit=(ta1)(tan)(ora)] (ga) {};
\node[anchor=east] at (ga.west) {$g$};
\draw[wire] (ora.north) -- ++(0,0.42);
\node[panel] at (-0.9,3.16) {(a) One gate};
\begin{scope}[xshift=7.2cm]
\foreach \x/\j in {0/1,2.05/2,4.5/n} {
  \foreach \i in {1,...,4} {
    \pgfmathsetmacro\cx{\x+0.4*(\i-1)}
    \draw[wire, fill=gray!10] (\cx,-0.12) -- (\cx-0.2,-1.5) -- (\cx+0.2,-1.5) -- cycle;
    \node[child] (b\j-\i) at (\cx,0) {};
  }
  \node[test] (tb\j) at ({\x+0.6},0.95) {$\in C$};
  \foreach \i in {1,...,4}
    \draw[wire] (b\j-\i.north) -- (tb\j.south);
}
\node at (3.875,0.95) {$\cdots$};
\node at (3.875,-0.75) {$\cdots$};
\node[orgate] (orb) at (2.85,1.95) {$\lor$};
\foreach \j in {1,2,n}
  \draw[wire] (tb\j.north) -- (orb);
\node[gatebox, fit=(tb1)(tbn)(orb)] (gb) {};
\node[anchor=east] at (gb.west) {$g$};
\draw[wire] (orb.north) -- ++(0,0.42) node[above, inner sep=1pt] {\small $f_d$};
\draw[wire] (5.84,-1.05) -- (6.15,-1.05) node[right, inner sep=1pt] {$f_{d-1}$};
\draw[decorate, decoration={brace, mirror, amplitude=3pt}, wire]
  (-0.2,-1.6) -- (5.9,-1.6) node[midway, below=3pt] {$x$};
\node[panel] at (-0.9,3.16) {(b) Composition};
\end{scope}
\end{tikzpicture}
\caption{(a) The gate $g$ outputs $1$ if at least one of its $n$ blocks belongs to $C$. (b) The tree $f_d$ has depth $d$. Each triangle represents a copy of $f_{d-1}$ on a disjoint set of input bits, and each circle represents its output. The leaves are the bits of $x$.}
\label{fig:tree}
\end{figure}

We replace each input bit of $g$ by the output of a copy of $g$ on a disjoint set of inputs. Repeating this construction gives a tree of depth $d$ whose leaves are independent uniform bits. Each internal vertex computes $g$ on the outputs of its $mn$ \emph{children}, the vertices immediately below it. Each child contributes one bit to the input of $g$, and we divide these $mn$ bits into $n$ blocks of $m$ bits each. We write $f_d$ for the function computed by this tree (as depicted in \Cref{fig:tree}).

Suppose each level multiplies the quantum upper bound by $q>1$ and the randomized lower bound by $cq^2$ for some constant $c>1$. At depth $d$, the quantum upper bound is $O(q^d)$, whereas the randomized lower bound is $\Omega\bigl((cq^2)^d\bigr)=\Omega\bigl((q^d)^{2+\log_q c}\bigr)$. Once we fix the gate, we increase only the depth $d$, so $\log_q c$ remains a positive constant. It therefore suffices to keep $q=O(\sqrt n)$ while making the randomized lower bound grow by a sufficiently large constant times $n$ per level.

\paragraph{How should we choose the set $C$?}
\begin{samepage}
Suppose $C$ consists of two complementary strings. The first query halves both the number of possible completions of a uniform block and the number of strings in $C$ consistent with the answer, leaving the probability of membership unchanged. However, the algorithm can typically rule out the one remaining string with a few more queries.
\end{samepage}

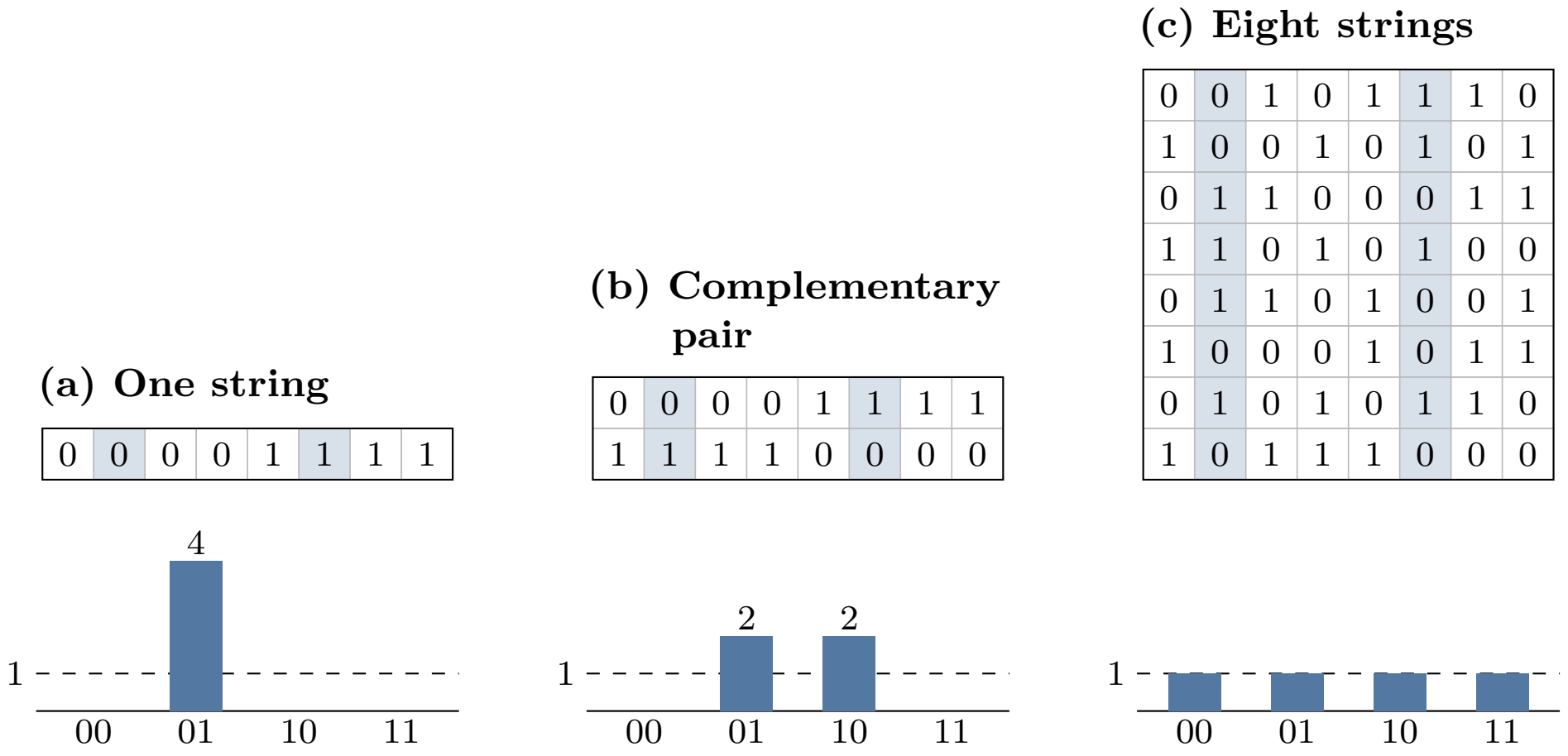
\begin{figure}[!htb]
\centering
\begin{tikzpicture}[font=\small]
\def\cs{0.41}\def\bw{0.42}\def\bu{0.30}\def\by{-1.85}
\def\panellabel#1 #2\relax{\settowidth{\hangindent}{#1 }\hangafter=1 #1 #2\par}
\def\patpanel#1#2#3#4#5{\begin{scope}[xshift=#1cm]
  \fill[linkblue!17] (\cs,0) rectangle (2*\cs,#2*\cs);
  \fill[linkblue!17] (5*\cs,0) rectangle (6*\cs,#2*\cs);
  \foreach \row [count=\r] in {#3} {
    \foreach \b [count=\c] in \row {
      \draw[gray!55, line width=0.25pt] ({(\c-1)*\cs},{(#2-\r)*\cs}) rectangle ({\c*\cs},{(#2-\r+1)*\cs});
      \node[font=\scriptsize, inner sep=0pt] at ({(\c-0.5)*\cs},{(#2-\r+0.5)*\cs}) {\b};
    }
  }
  \draw[line width=0.4pt] (0,0) rectangle (8*\cs,#2*\cs);
  \node[font=\footnotesize\bfseries, anchor=south west, inner sep=0pt, text width=8*\cs cm, align=left] at (0,#2*\cs+0.17) {\panellabel#5\relax};
  \draw[line width=0.4pt] (-0.05,\by) -- (8*\cs+0.05,\by);
  \draw[dashed, line width=0.4pt] (-0.05,\by+\bu) -- (8*\cs+0.05,\by+\bu);
  \node[font=\scriptsize, anchor=east, inner sep=1pt] at (-0.10,\by+\bu) {$1$};
  \foreach \h [count=\k] in {#4} {
    \pgfmathsetmacro\xc{(\k-0.5)*2*\cs}
    \ifdim\h pt>0pt
      \fill[linkblue!75] ({\xc-\bw/2},\by) rectangle ({\xc+\bw/2},{\by+\h*\bu});
      \ifnum\h>1
        \node[font=\scriptsize, anchor=south, inner sep=1.3pt] at (\xc,\by+\h*\bu) {$\h$};
      \fi
    \fi
    \node[font=\scriptsize, inner sep=1pt, anchor=north] at (\xc,\by-0.03) {\ifcase\k\or 00\or 01\or 10\or 11\fi};
  }
\end{scope}}
\patpanel{0}{1}{{0,0,0,0,1,1,1,1}}{0,4,0,0}{(a) One string}
\patpanel{4.4}{2}{{0,0,0,0,1,1,1,1},{1,1,1,1,0,0,0,0}}{0,2,2,0}{(b) Complementary pair}
\patpanel{8.8}{8}{{0,0,1,0,1,1,1,0},{1,0,0,1,0,1,0,1},{0,1,1,0,0,0,1,1},{1,1,0,1,0,1,0,0},{0,1,1,0,1,0,0,1},{1,0,0,0,1,0,1,1},{0,1,0,1,0,1,1,0},{1,0,1,1,1,0,0,0}}{1,1,1,1}{(c) Eight strings}
\end{tikzpicture}
\caption{Each row is a string in $C$. For each pair of answers at the two shaded positions, the bar shows the probability that a uniform block belongs to $C$ after seeing those answers, divided by the initial probability $p$. The dashed line corresponds to no change. Three pairs of answers rule out the block in (a) and two in (b). In (c), each pair occurs twice in the shaded columns, so the probability stays at $p$ for every pair of answers.}
\label{fig:patterns}
\end{figure}

For a large constant $\ell$, we would like the probability of membership to remain nearly unchanged after any $s<\ell$ queries. If even one pattern on $s$ positions is missing from $C$, seeing that pattern rules out the block immediately. We therefore seek a set in which every such pattern occurs with nearly the same frequency as in a uniform block. \Cref{fig:patterns} illustrates how the choice of $C$ affects what two queries reveal.

For sufficiently large even $m$, we sample $m$ strings independently and uniformly from the strings with equally many $0$s and $1$s. With high probability, the strings are distinct and every pattern on $s<\ell$ positions occurs in about a $2^{-s}$ fraction of them. We fix such a set $C$ before drawing the input.

After $s<\ell$ queries to distinct positions of a uniform block, about $|C|2^{-s}$ strings in $C$ remain among the $2^{m-s}$ possible completions. Thus
\[
 \Pr[\text{block belongs to }C\mid\text{answers to the }s\text{ queries}]
 \approx \frac{|C|2^{-s}}{2^{m-s}}=p.
\]
For the lower bound, we only need to control how far this probability can fall. We choose $C$ so that at least a $2^{-s}(1-s/\ell)$ fraction of its strings agree with any given answers at $s<\ell$ distinct positions. By the same calculation, the probability of membership then remains at least $p(1-s/\ell)$. Since this holds for every choice of positions and answers, it also holds when the algorithm chooses each position based on its previous answers. Requiring each string in $C$ to have equally many $0$s and $1$s keeps the gate outputs close to uniform under composition.

\paragraph{Why are $\Omega(\ell n)$ classical queries necessary?}
For a single gate, the best guess before making any queries is the more likely output. After seeing the answers, a classical algorithm can choose whichever output is now more likely. Since the probabilities of the two outputs change by the same amount in opposite directions, the gain in success probability is at most the expected absolute change in the probability that the gate outputs $1$.

How much can the algorithm gain by spreading its queries over many blocks? For our choice of $C$, revealing $s$ bits of a block decreases its probability of membership by at most $sp/\ell$. Thus even halving this probability requires $\Omega(\ell)$ queries to the block.

What if the algorithm tries to find a block in $C$? Some sequences of answers may raise the probability of membership all the way from $p$ to $1$. To see why this does not help much on average, consider \cref{fig:patterns}. In each panel, suppose we query the two shaded positions of a uniformly random block. The four possible answers $00,01,10,11$ are equally likely. For example, in (a), observing $01$ increases the probability of membership from $p$ to $4p$, whereas any of the other three answers decreases it to zero. Thus the increase in one case exactly balances the decreases in the other three. More generally, in each panel the total excess above the dashed line equals the total shortfall below it.

The same principle holds for adaptive queries. Averaging the conditional probability of membership over all possible executions gives $p$, so the expected increase equals the expected decrease. The expected absolute change is therefore at most $2p/\ell$ times the expected number of queries to the block.

How does this bound for one block translate into a bound for the gate? Once we fix the algorithm's coins and the answers it receives, the unread bits remain independent. We can therefore update the membership probabilities one block at a time. Changing one of them changes the probability that the gate outputs $1$ by at most the same amount, since that block matters only when all the others lie outside $C$. Summing over the $n$ blocks, we conclude that improving on the best constant guess by any fixed amount requires $\Omega(\ell/p)=\Omega(\ell n)$ queries in expectation.

\paragraph{Why do $O(\sqrt n)$ quantum queries still suffice?}
Since we eventually want to compose the gate with itself, we need a quantum upper bound that behaves well under composition. The dual adversary method allows us to construct vectors for a single gate, compose them directly, and convert them into a quantum algorithm only once, at the root of the tree.

The method assigns a vector $v_{x,i}$ to each bit position $i$ of each input $x$. For any two inputs $x$ and $y$ with different outputs, these vectors must satisfy $\sum_{i:x_i\ne y_i}\langle v_{x,i},v_{y,i}\rangle=1$. We call $\sum_i\|v_{x,i}\|^2$ the \emph{adversary cost} on input $x$. Up to a constant factor, a bound on this cost over a set of inputs gives a quantum query upper bound for computing the function on that set.

The vectors serve to prove the existence of a quantum algorithm, so we may use full knowledge of each input when constructing its vectors. The algorithm itself learns about the input only through queries.

Consider first the problem of deciding whether a block belongs to $C$. For $y\notin C$, the same vectors must satisfy the inner product condition for every $x\in C$. Using a separate coordinate of the adversary vectors for each $x$ would make this easy, but keeping the cost on each $x$ constant would then incur a cost of order $m$ on a typical $y$. The key is to use a single coordinate shared by all $x\in C$ to contribute $2/m$ at each position where $x$ and $y$ differ. If they differ in exactly $m/2$ positions, these contributions already sum to $1$. For each fixed $x$, a uniform block typically differs from $x$ in $m/2+O(\sqrt m)$ positions, so the sum is typically within $O(1/\sqrt m)$ of $1$.

We use a separate coordinate for each $x$ to bring this sum to $1$.
Since the cost is quadratic in the vector entries, we can distribute the correction over the differing positions at an expected cost of $O(1/m)$ per string. Summing over the $m$ strings in $C$ gives a total expected cost of $O(1)$ for all the corrections.

We can thus make a block harder to rule out classically while keeping its expected adversary cost constant. To see how the costs of the blocks combine, suppose first that the gate outputs $1$. We need only use the vectors for the first block in $C$, since on every input with output $0$ that same block lies outside $C$. For output $0$, on the other hand, we use the vectors for all $n$ blocks. The corresponding conditional expected costs are $O(1)$ and $O(n)$. Multiplying the vectors for output $1$ by a common factor and dividing those for output $0$ by the same factor preserves the required inner products. This lets us balance the two costs at their geometric mean, giving $q=O(\sqrt n)$ for either output, independently of $\ell$.

\paragraph{How do the bounds behave under composition?}
On the quantum side, a guarantee that each gate is evaluated correctly on most inputs does not ensure that all gates in a large tree are evaluated correctly on the same input. On the classical side, an algorithm can learn a little about many subtrees without determining the value of any of them. Both arguments must also account for the fact that the inputs to a gate at a higher level need no longer be exactly uniform.

\emph{Keeping the outputs close to uniform.}
Suppose each child independently outputs $1$ with probability $\alpha$. In each string in $C$, we can pair every $1$ with a $0$. For each pair, the probability that the two children output the corresponding bits of the string is $\alpha(1-\alpha)=1/4-(\alpha-1/2)^2$. Thus a small deviation of $\alpha$ from $1/2$ affects this probability only quadratically. For our choice of $m$ and $n$, this suffices to keep the gate outputs close to uniform at every level.

\emph{Quantum upper bound.}
For each fixed string in $C$, the children disagree with it in one position per pair on average, so the shared coordinate works as before. The parent chooses which blocks to use based on the children's outputs. Knowing a child's output can change its expected adversary cost. However, knowing the other children's outputs tells us nothing further about that subtree, since the subtrees depend on disjoint sets of input bits. It therefore suffices to bound the expected cost separately for each of the two possible outputs. These bounds multiply under composition.

At the root the expected adversary cost is at most $q^d$, so by Markov's inequality the cost is $O(q^d)$ on most inputs. Converting the vectors into a quantum algorithm at this point avoids losing a constant factor at every level and gives an algorithm using $O(q^d)$ queries on every input with small error on most inputs.

\emph{Randomized lower bound.}
The children have independent, nearly uniform outputs, so revealing $s$ of them in one block still decreases its probability of membership by at most $O(sp/\ell)$. The difficulty is that, as mentioned above, a classical algorithm can learn a little about many children without determining any of their outputs.

Suppose a child initially outputs a uniform bit. If the answers make $1$ more likely, we can reproduce the conditional distribution of the child's output by tossing a fair coin and occasionally replacing its outcome by $1$. Since only half of these replacements change the outcome on average, the probability of replacing the outcome must be twice the desired increase in the probability of $1$. If the answers make $0$ more likely, we replace the outcome by $0$ instead.

When the child's output is only nearly uniform, we draw from its original distribution in place of tossing a fair coin. The probability of replacing the outcome is still at most a constant times the absolute change in the probability of $1$. Since each replacement fixes one child's output in this representation, we can apply the bound for revealed bits even when the algorithm has only partial information about each child.

Conditioned on the algorithm's coins, queries and answers, the unqueried leaves remain independent. Since the children depend on disjoint sets of leaves, we can use this representation independently for each child. We now apply the bound for $s$ revealed bits and average over which outputs we fix. As for a single gate, the expected absolute change in the probability that the gate outputs $1$ is at most $O(p/\ell)$ times the sum of the expected absolute changes in the probabilities that its children output $1$.

If the algorithm improves on the best constant guess by a fixed amount, the expected absolute change at the root must be at least that large. By the bound above, the sum of the expected absolute changes for its children must be larger by a factor of $\Omega(\ell/p)$. Applying the same argument to each of these children gives another such factor, and so on down to the leaves. At the leaves, a queried bit contributes $1/2$ and an unqueried bit contributes zero, so this sum is half the expected number of distinct queries.

\begin{samepage}
\paragraph{Why is the separation superquadratic?}
Since $p=\Theta(1/n)$, each additional level multiplies the quantum upper bound by $q=O(\sqrt n)$ and the randomized lower bound by $\Omega(\ell n)$. The implicit constants are independent of $\ell$. We can therefore choose $\ell$ large enough, and then $m$ sufficiently large, that the randomized bound grows by a factor of $cq^2$ for some $c>1$. Fixing this gate and increasing the depth gives a separation with exponent $2+\log_q c>2$.

\end{samepage}
There is one remaining issue. Because the output of a single tree need not be perfectly uniform, a constant guess may already have a small advantage over random guessing. To obtain the lower bound for every fixed advantage, as required in \cref{thm:main}, we apply Shaltiel's XOR lemma~\cite{Sha03} to the parity of a constant number of independent copies of the tree, increasing the quantum query bound by only a constant factor.

\subsection{Discussion}

\paragraph{Related work.}
Our starting point, the \mathsc{tribes} function, illustrates how a worst-case speedup can be recovered under the uniform distribution. Replacing each input to the \mathsc{or} function by the \mathsc{and} of a suitably sized block of bits restores the quadratic speedup for search. One might therefore hope to obtain a superquadratic speedup by applying a similar modification to a known worst-case construction. It is unclear whether such a modification preserves the separation.

For total Boolean functions in the worst case, Beals et al.~\cite{BBCMW01} proved a polynomial upper bound on deterministic query complexity in terms of quantum query complexity. The optimal exponent is $4$~\cite{ABBLSS17,ABKRT21}. For randomized algorithms, several authors obtained superquadratic separations~\cite{ABK16,BS21,SSW21}, and a recent preprint by \mbox{OpenAI}~\cite{OAI26} reports an exponent of $4-o(1)$. These lower bounds require the algorithm to succeed on every input.

Even under the uniform distribution, the size of the separation depends on how we measure cost and error. Ambainis and de Wolf~\cite{AW01} obtained an exponential separation by averaging the query cost while requiring bounded error on every input. In our setting, the quantum query bound holds on every input, but the algorithm may err on a small fraction of inputs. In another variation, Yamakawa and Zhandry~\cite{YZ22} obtained a separation for search relative to a random oracle, whereas we consider the evaluation of a Boolean function.

The upper bounds for classical simulation also differ in their dependence on the error parameters $\tau$ and $\eta$. In particular, Turturean~\cite{Tur26} obtained a bound of $(4T)^8\tau^{-14}\eta^{-8}$ queries. Cakan, Khurana, and Tomer~\cite{CKT26} improved the dependence on the failure probability to give a bound polynomial in $T$, $1/\tau$, and $\log(1/\eta)$.

Another question is whether a quantum algorithm is easier to simulate when it makes many of its queries in parallel. An algorithm with $r$ rounds divides its $T$ queries into $r$ batches, making the queries in each batch in parallel and performing arbitrary quantum computation between batches. For fixed error parameters, Blanc, Docter, Strassle, and Tan~\cite[Theorem~1]{BDST26} showed that $2^{O(r^2)}T^{O(r)}$ classical queries suffice to simulate such an algorithm. For constant $r$, this bound is polynomial in $T$ but leaves open whether a quadratic bound suffices.

\paragraph{Concurrent work.}
After completing this work, we learned that Arunachalam~\cite{Aru26} independently obtained a superquadratic separation between quantum and randomized query complexity under the uniform distribution.

\paragraph{Open questions.}
\begin{enumerate}
\setlength{\itemsep}{5pt}
\setlength{\parskip}{0pt}
\item \textbf{What is the optimal exponent for classical simulation?}
For fixed $\tau,\eta\in(0,1/2)$, the exponent lies between $2+\delta$ and $5$. A more refined analysis of our construction by GPT Astra~6.3 suggests that one can take $\delta=4\times10^{-5}$, although we have not independently verified the details. The proof of \cref{thm:main} does not rely on this estimate. By \cref{thm:equiv}, improving either bound for one of the three formulations would improve it for all three. Can we reduce the exponent for classical simulation below $5$? Conversely, can we improve the lower bound by constructing a Boolean function with a larger quantum speedup?

\item \textbf{Is a superquadratic separation possible in a constant number of rounds?}
Our construction uses trees of increasing depth, and our quantum algorithm makes its queries sequentially. Must the number of rounds grow with $T$ to obtain a separation with exponent strictly greater than two? In particular, can every $T$-query quantum algorithm that uses a fixed number of rounds be simulated using $T^{2+o(1)}$ classical queries?
\end{enumerate}

\section{Preliminaries}

Let $[N]\coloneqq\{1,\ldots,N\}$. We represent the random oracle by a string $x\in\{0,1\}^N$ of independent uniform bits. A classical query to $i \in [N]$ returns $x_i$. A quantum query maps $\ket{i,b}$ to $\ket{i,b\oplus x_i}$. We count only queries to $x$. A simulator knows $\mathcal A$ and can use private randomness.

\paragraph{Adversary bound.}
We use the vector formulation of the dual adversary bound~\cite{Rei11,LMRSS11}.

\begin{definition}\label[definition]{def:dual}
Let $f\colon \mathcal D_f\to\{0,1\}$, where $\mathcal D_f\subseteq\{0,1\}^N$. A feasible solution to the dual adversary program for $f$ is a family of real vectors $v_{x,i}$, for $x\in \mathcal D_f$ and $i\in[N]$, satisfying
\begin{equation}\label{eq:dual}
  \sum_{i:x_i\ne y_i}\langle v_{x,i},v_{y,i}\rangle
  =\ind_{f(x)\ne f(y)}\qquad\text{for every }x,y\in \mathcal D_f
\end{equation}
where $\ind$ denotes the indicator function.
We call $\sum_i\|v_{x,i}\|^2$ the \emph{adversary cost} of this solution on input $x$. For a random input $Y$, the \emph{conditional expected cost} for output $b$ with $\Pr[f(Y)=b]>0$ is $\E[\sum_i\|v_{Y,i}\|^2\mid f(Y)=b]$.
\end{definition}

As is well known, it suffices to verify~\eqref{eq:dual} when $f(x)\ne f(y)$: replacing $v_{x,i}$ by $v_{x,i}\otimes\ket{x_i\oplus f(x)}$ preserves the cost on every input, leaves each term of \eqref{eq:dual} unchanged when $f(x)\ne f(y)$, and makes it zero when $f(x)=f(y)$ (cf.~\cite[Theorem~3.4]{LMRSS11}).

\begin{lemma}[{\cite[Theorem~1.3 and Lemma~2.1]{Rei11}}]\label[lemma]{lem:algorithm}
Suppose $f$ admits a feasible solution of cost at most $q_f$ on every input in $\mathcal D_f$. For every fixed $0<\varepsilon<1/2$, there is a quantum algorithm making $O(q_f)$ queries on every input and computing $f(x)$ with error at most $\varepsilon$ for every $x\in \mathcal D_f$.
\end{lemma}

\paragraph{Composition.}
We adapt the tensor product argument of Lee et al.~\cite[Lemmas~5.1 and~A.2(11)]{LMRSS11} to the composition of $g$ with copies of $f$ on disjoint inputs. The contribution of each copy of $f$ to the total cost can depend on its output, so we bound the expected cost separately for each output.

\begin{lemma}\label[lemma]{lem:compose}
Let $X^{(j)}$ be independent copies of a random input to $f$, one for each input position $j$ of $g$. Let $Y_j=f(X^{(j)})$ and suppose $Y=(Y_j)_j$ lies in the domain of $g$ with probability $1$. Suppose $f$ on $X^{(j)}$ and $g$ on $Y$ admit feasible dual adversary solutions with conditional expected costs at most $q_f$ and $q_g$, respectively, for either output. Then the composition admits a feasible solution with conditional expected cost at most $q_fq_g$ for either output.
\end{lemma}

\begin{proof}
Let $u$ and $v$ be the solutions for $f$ and $g$, respectively. For an input $x$ with blocks $x^{(j)}$, let $y_j=f(x^{(j)})$ and $y=(y_j)_j$. Assign to bit $i$ of block $j$ the vector $v_{y,j}\otimes u_{x^{(j)},i}$. By~\eqref{eq:dual} for $f$, block $j$ contributes zero if the two inputs to that copy of $f$ have the same output. Otherwise it contributes the inner product of the vectors for $g$ at position $j$. Summing over $j$ and applying~\eqref{eq:dual} for $g$ proves feasibility.

Condition on $Y=y$, which fixes the vectors for $g$. By independence, the distribution of $X^{(j)}$ is the same as when we condition only on $Y_j=y_j$. Thus each copy of $f$ has expected cost at most $q_f$, and the expected cost of the composition is at most $q_f\sum_j\|v_{y,j}\|^2$. Averaging over $y$ conditioned on $g(Y)=b$ gives the bound $q_fq_g$ for either output $b$.
\end{proof}

\paragraph{Parity of independent copies.}
For a Boolean function $f$, let $f^{\oplus k}$ denote the parity of $k$ copies of $f$ on disjoint inputs. We use the following consequence of Shaltiel's XOR lemma for decision trees~\cite[Theorem 5.2]{Sha03}.

\begin{lemma}[XOR lemma]\label[lemma]{lem:xor}
Let $r\ge0$ and $k\ge1$ be integers and let $0<\rho<1/2$. Suppose every deterministic decision tree of depth at most $r$ computes $f$ on a uniform input with probability at most $1-\rho$. Then every randomized algorithm making at most $r$ queries on every execution computes $f^{\oplus k}$ on independent uniform inputs with probability at most $1/2+(1-2\rho)^k/2$.
\end{lemma}

\begin{proof}
Shaltiel defines the advantage of a class of algorithms on a function as twice its best success probability under the uniform distribution minus $1$. The hypothesis states that depth-$r$ trees have advantage at most $1-2\rho$ on $f$, and his theorem bounds the advantage on $f^{\oplus k}$ by $(1-2\rho)^k$ for every deterministic tree that makes at most $r$ queries to each copy on every path from the root to a leaf. Such a tree may interleave its queries to different copies adaptively.
This applies to an algorithm making at most $r$ queries in total. The randomized statement follows by fixing the coins.
\end{proof}

\section{Separation}

\subsection{Function construction}

Let $m$ be a positive even integer and let $C$ be a nonempty set of at most $m$ strings in $\{0,1\}^m$, each of Hamming weight $m/2$. A uniform string in $\{0,1\}^m$ belongs to $C$ with probability $p=|C|2^{-m}$. Let $n$ be the least integer such that $(1-p)^n\le1/2$ (i.e., $n=\ceil{1/\log_2(\frac{1}{1-p})}$).

\begin{definition}\label[definition]{def:gate}
For $x^{(1)},\ldots,x^{(n)}\in\{0,1\}^m$, let
\[
 g(x^{(1)},\ldots,x^{(n)})=\bigvee_{j=1}^n\ind_{x^{(j)}\in C}.
\]
Let $f_0$ be the identity on one bit. For $d\ge1$, obtain $f_d$ by substituting a copy of $f_{d-1}$ on disjoint inputs for each of the $mn$ bits of $g$.
\end{definition}

Each application of $g$ is a \emph{gate}. The formula for $f_d$ can be viewed as a tree with a gate at each non-leaf vertex. The $mn$ vertices directly below a gate in the tree are its \emph{children}. Their outputs are the input bits of the gate, grouped into $n$ \emph{blocks} $x^{(1)},\ldots,x^{(n)}$ of $m$ bits each. The tree for $f_d$ has \emph{depth} $d$, meaning that each path from the root to a leaf contains $d$ gates. Its $(mn)^d$ leaves correspond to the independent uniform bits of the oracle $X$.

The set $C$ is part of the definition of $g$. We choose it before drawing the oracle, so algorithms may depend on it.
We show that the probability of a gate outputting $1$ stays within $p$ of $1/2$ at every level. Since $p\le m2^{-m}$, we take $m$ sufficiently large that $2mp\le1$.

At each level, let $\alpha$ be the probability that a given child outputs $1$ and let $\beta$ be the probability that a given block belongs to $C$. Both probabilities are the same for all gates at that level. For gates whose children are leaves, $\alpha=1/2$ and $\beta=p$. The probability that a gate outputs $1$ becomes $\alpha$ for the next level.

\begin{lemma}\label[lemma]{lem:output}
Suppose the children of a gate have independent outputs, each equal to $1$ with the same probability $\alpha$, where $|\alpha-1/2|\le p$. Then $\beta=p(1-4(\alpha-1/2)^2)^{m/2}$. Given that a block belongs to $C$, it is uniform on $C$. The gate outputs $1$ with probability in $[1/2-p,1/2+p]$.
\end{lemma}

\begin{proof}
Under the given distribution, every string in $C$ has probability $\alpha^{m/2}(1-\alpha)^{m/2}$. This implies uniformity of the conditional distribution, and multiplying by $|C|$ and rearranging gives the formula for $\beta$. By independence, the gate outputs $1$ with probability $h(\beta)$, where $h(t) \coloneqq 1-(1-t)^n$ is the probability that at least one of $n$ independent blocks belongs to $C$ when each does so with probability $t$. When the children have independent uniform outputs, $\beta=p$. We show that $1/2 \le h(p) \le 1/2 + p/2$ and $0 \le h(p) - h(\beta) \le p$, which together give the claim.

By the choice of $n$, $(1-p)^n\le1/2$ and $(1-p)^{n-1}>1/2$. Multiplying the second inequality by $1-p$ gives $1/2\le h(p)<1/2+p/2$.

To bound $np$, use $1-p\le e^{-p}$ to obtain $1/2<(1-p)^{n-1}\le e^{-(n-1)p}$. Taking logarithms gives $(n-1)p<\ln 2$. Thus $np<\ln 2+p<1$, since $2mp\le1$ and $m\ge2$ imply $p\le1/4$.

By Bernoulli's inequality,
\[
 0\le p-\beta
 =p\bigl[1-(1-4(\alpha-1/2)^2)^{m/2}\bigr]
 \le 2mp(\alpha-1/2)^2\le 2mp^3 .
\]
On $[0,1]$, $h'(t) = n(1-t)^{n-1}$ lies between $0$ and $n$. Since $\beta \le p$, it follows that $0 \le h(p)-h(\beta) \le n(p-\beta) \le 2mnp^3 \le 2mp^2 \le p$, where the last two inequalities use $np<1$ and $2mp \le 1$.

Therefore $h(\beta) \in [h(p)-p,h(p)] \subseteq [1/2-p,1/2+p]$, as claimed.
\end{proof}

Gates at the same level depend on disjoint sets of leaves and have identical distributions. Thus \cref{lem:output} applies at every level, starting with $\alpha=1/2$ at the leaves.

\subsection{Quantum upper bound}
\label{sec:upper}

We first construct adversary vectors for membership in $C$, then for the gate $g$. We compose these vectors at each level using \cref{lem:compose}. We then apply \cref{lem:algorithm} to the resulting solution for $f_d$.

\paragraph{One block.}
Fix $x\in C$ and $y\notin C$.
Let $\dist(x,y)$ denote their Hamming distance.
We can satisfy the dual adversary constraint \eqref{eq:dual} by making each differing position contribute $1/\dist(x,y)$. For a fixed $y$, the same vectors $v_{y,i}$ must satisfy the constraint for every $x\in C$.

For a random block $y$, the distance $\dist(x,y)$ is typically close to $m/2$. We therefore use one coordinate to contribute $2/m$ for every $x\in C$ and a separate coordinate for each $x$ to contribute the difference $1/\dist(x,y)-2/m$.

\begin{lemma}\label[lemma]{lem:block}
Membership in $C$ admits a feasible solution of cost $O(1)$ on each $x\in C$ and conditional expected cost $O(1)$ for output zero under the hypotheses of \cref{lem:output}.
\end{lemma}

\begin{proof}
Let $(e_x)_{x\in C}$ be an orthonormal basis. For $x\in C$, take $v_{x,i}=(1,e_x)/\sqrt m$ for all $i$. The adversary cost on $x$ is $2$. For $y\notin C$, take
\begin{equation}
 v_{y,i}=\frac1{\sqrt m}\left(2,\ \sum_{x\in C:\,x_i\ne y_i}
                   \left(\frac m{\dist(x,y)}-2\right)e_x\right).
\label{eq:vyi}
\end{equation}

First we verify~\eqref{eq:dual}. For $x\in C$, $y\notin C$, and $i$ with $x_i\ne y_i$, only the first coordinate and the coordinate along $e_x$ contribute to the inner product. Hence
\[
 \sum_{i:x_i\ne y_i}\langle v_{x,i},v_{y,i}\rangle
   =\sum_{i:x_i\ne y_i}\frac{2+m/\dist(x,y)-2}{m}
   =\sum_{i:x_i\ne y_i}\frac{1}{\dist(x,y)}=1.
\]
The last sum has exactly $\dist(x,y)$ terms. This proves~\eqref{eq:dual} for different outputs, which suffices by the observation after \cref{def:dual}.

The first coordinate of \eqref{eq:vyi} contributes $m(2/\sqrt m)^2=4$ to the cost on $y$. The coordinate along $e_x$ can be nonzero only at the $\dist(x,y)$ positions where $x_i\ne y_i$. Thus
\begin{equation}
 \sum_i\|v_{y,i}\|^2
 =4+\sum_{x\in C}\frac{\dist(x,y)}{m}\left(\frac{m}{\dist(x,y)}-2\right)^2
 =4+\sum_{x\in C}\frac{(m-2\dist(x,y))^2}{m \dist(x,y)}.
\label{eq:ycost}
\end{equation}

Let $Y$ be a block of independent bits, each equal to $1$ with probability $\alpha$. Fix $x\in C$. Since $x$ has Hamming weight $m/2$, the probability that $Y_i\ne x_i$ is $\alpha$ at half the positions and $1-\alpha$ at the other half. Thus $\dist(x,Y)$ has mean $m/2$ and variance $m\alpha(1-\alpha)\le m/4$.

Set the summand for $x$ in \eqref{eq:ycost} to zero when $Y\in C$. If $\dist(x,Y)\ge m/4$, the summand is at most $4(m-2\dist(x,Y))^2/m^2$, whose unconditional expectation is at most $4/m$. Otherwise the summand is at most $m$, and this case has probability at most $e^{-\Omega(m)}$ by a Chernoff bound.

Each summand therefore has expectation $O(1/m)$. There are at most $m$ summands, and conditioning on $Y\notin C$ divides their expectations by $1-\beta\ge1-p\ge1/2$. Adding the cost of the first coordinate gives the claimed $O(1)$ bound.
\end{proof}

\paragraph{One gate.}
Call an input positive if the gate outputs $1$ and negative otherwise.

\begin{lemma}\label[lemma]{lem:gate}
There is a feasible solution for $g$ with conditional expected cost at most $q=O(\sqrt n)$ for either output, uniformly over the input distributions in \cref{lem:output}.
\end{lemma}

\begin{proof}
On a positive input, use the vectors of \cref{lem:block} on the first block in $C$ and zero vectors elsewhere. On a negative input, use the vectors of \cref{lem:block} on every block. For any pair of inputs with different outputs, the selected block contributes $1$ to~\eqref{eq:dual} and every other block contributes zero.

The cost on a positive input is $O(1)$. On a negative input all $n$ blocks lie outside $C$. By independence, learning that the other blocks lie outside $C$ gives no information about block $j$. Thus the distribution of block $j$ given $g=0$ is its original distribution conditioned on lying outside $C$. By \cref{lem:block}, the conditional expected cost of each block is $O(1)$. By linearity of expectation, the conditional expected cost of the gate is therefore at most $n\cdot O(1)=O(n)$.

Finally, multiply the vectors for positive inputs by $n^{1/4}$ and those for negative inputs by $n^{-1/4}$. This preserves the required inner products. Since costs are squared norms, both conditional expected costs become $O(\sqrt n)$.
\end{proof}

\begin{proposition}\label[proposition]{prop:quantum}
For every fixed $0<\varepsilon<1/2$, there is a quantum algorithm $\mathcal A$ making $O(q^d)$ queries on every input such that $\Pr_X[|p_{\mathcal A}(X)-f_d(X)|\le\varepsilon]\ge1-\varepsilon$.
\end{proposition}

\begin{proof}
For $f_0$, setting both vectors to $1$ gives a feasible solution of cost $1$. By \cref{lem:output,lem:gate}, the same bound $q$ applies at every gate. Applying \cref{lem:compose} at each level gives a conditional expected cost of at most $q^d$ for either output, and hence an expected cost of at most $q^d$.

In general, if a feasible solution has expected cost at most $q_f$, Markov's inequality gives a set $\mathcal D'$ of probability at least $1-\varepsilon$ on which every input has cost at most $q_f/\varepsilon$. Restricting the vectors to $\mathcal D'$ preserves~\eqref{eq:dual} on that set. By \cref{lem:algorithm}, for fixed $\varepsilon$ the resulting circuit makes $O(q_f)$ queries on every input and has error at most $\varepsilon$ on $\mathcal D'$. The set $\mathcal D'$ is used to design the circuit. We run this same circuit on every input without testing membership in $\mathcal D'$.

Taking $q_f=q^d$ and $X$ uniform gives $|p_{\mathcal A}(X)-f_d(X)|\le\varepsilon$ on a set of probability at least $1-\varepsilon$.
\end{proof}

\subsection{Randomized lower bound}
\label{sec:lower}

Fix a randomized algorithm. Its \emph{transcript} $\mathcal T$ consists of its private coins and the sequence of queries and answers. For an event $\mathcal E$, let $\Delta(\mathcal E)\coloneqq\E|\Pr[\mathcal E\mid\mathcal T]-\Pr[\mathcal E]|$ denote the expected absolute change in its probability.

Once the coins are fixed, every input consistent with the answers gives the same transcript. Hence, conditioned on $\mathcal T$, the unqueried bits remain independent and uniform. The children of a gate depend on disjoint sets of leaves, so their outputs remain independent. The conditional probability of outputting $1$ may differ from child to child.

Averaging $\Pr[\mathcal E\mid\mathcal T]$ over transcripts gives $\Pr[\mathcal E]$. Thus the expected increase in probability under conditioning on $\mathcal T$ equals the expected decrease. With $x_+\coloneqq\max\{x,0\}$, this gives
\begin{equation}\label{eq:change}
 \Delta(\mathcal E)=2\E\big(\Pr[\mathcal E]-\Pr[\mathcal E\mid\mathcal T]\big)_+
     =2\E\big(\Pr[\mathcal E\mid\mathcal T]-\Pr[\mathcal E]\big)_+ .
\end{equation}
We use the expected decrease for a block and the expected increase for the gate.

\paragraph{Membership in $C$.}
A \emph{pattern} on a set $S\subseteq[m]$ of size $s$ is an assignment $z\in\{0,1\}^S$. For the randomized lower bound, we assume that $C$ satisfies the following condition for a fixed real $\ell\ge1$, whose value we choose in \cref{sec:main}. For every such pattern,
\begin{equation}\label{eq:list}
 \frac{|\{x\in C:x_S=z\}|}{|C|}\ge 2^{-s}(1-s/\ell),
\end{equation}
where $x_S$ denotes the restriction of $x$ to $S$. It suffices to check~\eqref{eq:list} for $1\le s<\ell$ since equality holds for $s=0$ and the right-hand side is nonpositive for $s\ge\ell$.

Consider a gate as in \cref{lem:output}. Let $\mathcal E_i$ be the event that child $i$ outputs $1$ and $\mathcal M_j$ the event that block $j$ belongs to $C$. Before and after conditioning on the transcript $\mathcal T$, the probabilities are
\[
\begin{aligned}
 \alpha &= \Pr[\mathcal E_i],  & \alpha_i &\coloneqq \Pr[\mathcal E_i\mid\mathcal T],\\
 \beta  &= \Pr[\mathcal M_j], & \beta_j  &\coloneqq \Pr[\mathcal M_j\mid\mathcal T].
\end{aligned}
\]
The probabilities $\alpha$ and $\beta$ are the same for all gates at that level, whereas $\alpha_i$ and $\beta_j$ depend on the transcript and may differ among children and blocks.

We first bound the decrease in the probability that a block belongs to $C$ when we learn some of its bits. We then extend the bound to arbitrary conditional probabilities $\alpha_i$.

\begin{lemma}\label[lemma]{lem:decrease}
For each block $j$, condition~\eqref{eq:list} implies
\[
 \Delta(\mathcal M_j)\le\frac{2p(1/\ell+2p)}{1/2-p}\sum_{i\text{ in block }j}\Delta(\mathcal E_i).
\]
\end{lemma}

\begin{proof}
Fix a pattern on $s$ positions in block $j$. Its probability is at most $(1/2+p)^s$. Conditioned on $\mathcal M_j$, the block is uniform on $C$ by \cref{lem:output}, so the pattern has probability at least $2^{-s}(1-s/\ell)$ by~\eqref{eq:list}. For $s<\ell$, Bayes' rule bounds the probability of $\mathcal M_j$ given the pattern from below by
\[
 \beta\,\frac{2^{-s}(1-s/\ell)}{(1/2+p)^s}
 =\beta\,\frac{1-s/\ell}{(1+2p)^s}
 \ge\beta\bigl(1-s(1/\ell+2p)\bigr),
\]
where $(1+2p)^{-s}\ge1-2ps$. For $s\ge\ell$ the last expression is nonpositive. Thus fixing $s$ bits decreases the probability of $\mathcal M_j$ by at most $sp(1/\ell+2p)$, since $\beta\le p$.

For independent bits with arbitrary probabilities $\alpha_i$ of being $1$, we claim that
\[
 \beta-\beta_j
 \le \frac{p(1/\ell+2p)}{1/2-p}\sum_{i\text{ in block }j}|\alpha_i-\alpha|.
\]
Fix all probabilities except $\alpha_i$. Conditioning on bit $i$ expresses $\beta_j$ as a weighted average of two constants with weights $1-\alpha_i$ and $\alpha_i$. Thus both sides are affine in $\alpha_i$ on each of $[0,\alpha]$ and $[\alpha,1]$. On each interval their difference attains its maximum at an endpoint. Applying this argument one bit at a time, it suffices to consider $\alpha_i\in\{0,\alpha,1\}$ for every $i$.

This amounts to fixing a pattern and leaving the remaining bits at their original probabilities. Each fixed bit contributes at least $1/2-p$ to the sum, so the claim follows from the bound for a fixed pattern. Since the right-hand side is nonnegative, it also bounds $(\beta-\beta_j)_+$.

Fix a transcript $\mathcal T$. The children in block $j$ remain independent, so the preceding bound applies to their conditional probabilities $\alpha_i$. Now average over $\mathcal T$. By definition, $\Delta(\mathcal E_i)=\E_{\mathcal T}|\alpha_i-\alpha|$, and by~\eqref{eq:change}, $\Delta(\mathcal M_j)=2\E_{\mathcal T}[(\beta-\beta_j)_+]$.
Substituting these identities into the averaged inequality proves the lemma.
\end{proof}

\paragraph{Evaluating a gate.}
We now bound the change in the probability that a gate outputs $1$ in terms of the changes for its children.
\begin{lemma}\label[lemma]{lem:gate-lb}
Let $\mathcal E$ be the event that a gate outputs $1$. Then
\[
 \Delta(\mathcal E)\le\kappa\sum_i \Delta(\mathcal E_i),
 \qquad
 \kappa\coloneqq\frac{1+2p}{1-p}\cdot\frac{p(1/\ell+2p)}{1/2-p}.
\]
\end{lemma}

\begin{proof}
The blocks are independent both before and after conditioning on the transcript. Hence $\Pr[\mathcal E]=1-(1-\beta)^n$ and $\Pr[\mathcal E\mid\mathcal T]=1-\prod_{j=1}^n(1-\beta_j)$.

Fix the transcript. Then $\Pr[\mathcal E] = P(\beta,\ldots,\beta)$ and $\Pr[\mathcal E \mid \mathcal T] = P(\beta_1,\ldots,\beta_n)$, where $P(u_1,\ldots,u_n) \coloneqq 1 - \prod_{j=1}^n (1-u_j)$ is the probability that the gate outputs $1$ when its blocks belong to $C$ independently with probabilities $u_1,\ldots,u_n$. Increasing one argument $u_j$ by $t$, with the others fixed, increases $P$ by $t\prod_{i \ne j}(1-u_i)$, which is $t$ times the probability that all other blocks lie outside $C$.

Start with all $n$ probabilities equal to $\beta$. At step $j$, raise the probability for block $j$ to $\max\{\beta,\beta_j\}$. The increase at this step is
\[
 (\beta_j-\beta)_+
 (1-\beta)^{n-j}\prod_{i<j}\bigl(1-\max\{\beta,\beta_i\}\bigr)
 \le (\beta_j-\beta)_+(1-\beta)^{n-1}.
\]
The total increase is the sum of these successive increases. The initial probability of output $1$ is $\Pr[\mathcal E]$, and the final probability is at least $\Pr[\mathcal E\mid\mathcal T]$ since $P$ is increasing in each argument. Therefore
\[
 \big(\Pr[\mathcal E\mid\mathcal T]-\Pr[\mathcal E]\big)_+
 \le (1-\beta)^{n-1}\sum_j(\beta_j-\beta)_+ .
\]
Taking expectations and using~\eqref{eq:change} gives $\Delta(\mathcal E)\le(1-\beta)^{n-1}\sum_j\Delta(\mathcal M_j)$. By \cref{lem:output}, $(1-\beta)^{n-1}=\Pr[\mathcal E^c]/(1-\beta)\le(1/2+p)/(1-p)$. The claim now follows by applying \cref{lem:decrease} to each block.
\end{proof}

\paragraph{Recursive composition.}
At a leaf the algorithm either knows the bit exactly or has no information about it.

\begin{proposition}\label[proposition]{prop:random}
For $\gamma>p$, a randomized algorithm that computes $f_d(X)$ with probability at least $1/2+\gamma$ makes at least $2(\gamma-p)\kappa^{-d}$ queries in expectation.
\end{proposition}

\begin{proof}
The conditional probability that a leaf is $1$ is $1/2$ if it was not queried, and zero or one otherwise. Thus $\Delta$ for a leaf is half its probability of being queried. Summing over the leaves counts half the expected number of distinct queries.

Let $\mathcal E$ be the event $f_d(X)=1$. Iterating \cref{lem:gate-lb} down the tree gives $\Delta(\mathcal E)\le(\kappa^d/2)\,\E[\text{number of queries}]$.

Given the transcript, the best choice is the more likely of the two outputs. By the triangle inequality, the success probability is at most
\[
 \frac12+\E\left|\Pr[\mathcal E\mid\mathcal T]-\frac12\right|
 \le \frac12+\E\big|\Pr[\mathcal E\mid\mathcal T]-\Pr[\mathcal E]\big|
               +\left|\Pr[\mathcal E]-\frac12\right|
 \le\frac12+\Delta(\mathcal E)+p.
\]
Here the second expectation is $\Delta(\mathcal E)$ by definition, and $\lvert\Pr[\mathcal E]-1/2\rvert\le p$ by \cref{lem:output}. Success probability at least $1/2+\gamma$ therefore requires at least $2(\gamma-p)\kappa^{-d}$ queries in expectation.
\end{proof}

\subsection{Proof of the main theorem}\label{sec:main}

As a warmup, we recover the quadratic separation for the \mathsc{tribes} function, which asks whether some block equals $1^m$. Complementing the first $m/2$ bits in each block preserves the uniform distribution and the query complexity, so we may equivalently use a single gate with $C=\{0^{m/2}1^{m/2}\}$. Condition~\eqref{eq:list} holds with $\ell=1$, so $\kappa=O(p)$. Since $n=\Theta(1/p)$, \cref{prop:quantum,prop:random} at depth one give the claimed $O(\sqrt n)$ and $\Omega(n)$ bounds for any fixed small error and all sufficiently large even $m$.

To go beyond the quadratic separation we consider larger $\ell$.

\begin{proof}[Proof of \cref{thm:main}]
\emph{Choosing the gate.}
By \cref{lem:gate}, $pq^2=O(pn)=O(1)$ with an absolute constant, independently of $\ell$. By \cref{lem:gate-lb}, $\kappa/p=O(1/\ell+p)$. Hence $\kappa q^2=O(1/\ell+p)$. Fix $\ell$ sufficiently large. Since $p\le m2^{-m}$, for every sufficiently large even $m$ we have $\kappa q^2<1$ as long as we can find a set $C$ satisfying~\eqref{eq:list}.

Sample $m$ strings independently and uniformly among strings of weight $m/2$. Fix $1\le s<\ell$ and a pattern on $s$ positions. In one draw, reveal the positions in order. After $i$ positions have been revealed, there are $m-i$ positions left, of which at least $m/2-i$ contain the next required bit. Hence the probability of the pattern is at least
\[
 \prod_{i=0}^{s-1}\frac{m/2-i}{m-i}
 \ge \left(\frac12-\frac{s}{m}\right)^s
 \ge 2^{-s}\left(1-\frac{s}{2\ell}\right)
\]
for all sufficiently large $m$. Indeed, the middle expression tends to $2^{-s}$, and there are only finitely many $s<\ell$.

By a Chernoff bound, the probability that the frequency falls below $2^{-s}(1-s/\ell)$ is $e^{-\Omega_\ell(m)}$. There are at most $\sum_{1\le s<\ell}2^s\binom ms$ patterns, polynomially many in $m$ for fixed $\ell$. The probability of a repeated string is at most $\binom m2/\binom m{m/2}=o(1)$. A union bound gives a set of $m$ distinct strings satisfying~\eqref{eq:list}.

Fix such a gate with $q>1$. Since $\kappa q^2<1$, there is an absolute constant $\delta>0$ such that $\kappa^{-1}=q^{2+\delta}$.

\emph{Choosing the function.}
By \cref{prop:random}, a single tree suffices when $\gamma>p$. To handle every $\gamma>0$ with the same gate, we take the parity of a constant number of independent copies.
Fix $0<\rho<1/2-p$ and let $r$ be the minimum depth of a deterministic decision tree that computes $f_d$ on a uniform input with probability at least $1-\rho$. Such a tree makes at most $r$ queries, so \cref{prop:random} with $1/2 - \rho$ in place of $\gamma$ gives $r\ge 2(1/2-\rho-p)\kappa^{-d}=\Omega(\kappa^{-d})$. Choose $k$ such that $(1-2\rho)^k\le\gamma$ and let $f=f_d^{\oplus k}$, so $N=k(mn)^d$. By the minimality of $r$, every deterministic decision tree of depth at most $r-1$ computes $f_d$ with probability less than $1-\rho$. Thus \cref{lem:xor}, with $r-1$ in place of $r$, shows that every randomized algorithm making fewer than $r$ queries on every execution computes $f$ with probability at most $1/2+(1-2\rho)^k/2\le1/2+\gamma/2$.

Now consider a randomized algorithm that computes $f$ with probability at least $1/2+\gamma$. If we stop it just before its $r$th query and return an arbitrary bit, the result makes fewer than $r$ queries on every execution, so by the previous paragraph it succeeds with probability at most $1/2 + \gamma/2$. The two algorithms give the same output unless the original makes at least $r$ queries. The original algorithm therefore makes at least $r$ queries with probability at least $\gamma/2$, giving an expected query cost of at least $\gamma r/2=\Omega(\kappa^{-d})$.

\emph{Choosing the depth.}
Run the quantum algorithm of \cref{prop:quantum} on each copy with error parameter $\varepsilon/k$ and output the parity. By a union bound over the $k$ copies, on at least a $1-\varepsilon$ fraction of inputs every copy has error probability at most $\varepsilon/k$. Fix such an input. A second union bound shows that the probability of computing any copy incorrectly is at most $\varepsilon$.

Since $k$ and $\varepsilon$ are fixed, the quantum algorithm makes $O(q^d)$ queries in total. Choose the largest $d$ with $q^d$ at most a sufficiently small fixed multiple of $T$. This ensures at most $T$ queries. Maximality gives $q^{d+1}=\Omega(T)$, so $q^d=\Theta(T)$ since $q$ is fixed. Substituting $\kappa^{-1}=q^{2+\delta}$ in the randomized lower bound gives
\[
 \Omega(\kappa^{-d})=\Omega\bigl((q^d)^{2+\delta}\bigr)=\Omega(T^{2+\delta}).
 \qedhere
\]
\end{proof}

\section*{Acknowledgments}

This work received support from the National Science Foundation (grant 26-17356) and the Department of Energy, Office of Science, Office of Advanced Scientific
Computing Research, Accelerated Research in Quantum Computing program.

\bibliographystyle{alpha}
\bibliography{references}

\clearpage
\appendix
\section{Equivalence of evaluation and simulation}\label{app:equiv}

In this appendix we show that the three problem formulations in \cref{sec:intro} have the same separation exponent.

\begin{definition}[Classical query complexity]\label[definition]{def:formulations}
Let $X$ be uniform on $\{0,1\}^N$ and let $\mathcal A$ be a quantum algorithm making at most $T$ queries on every input. Let $p_{\mathcal A}(x)=\Pr[\mathcal A(x)=1]$ denote the acceptance probability of $\mathcal A$ on input $x$. A classical algorithm $\mathcal B$ queries the same input $X$. Its output $\mathcal B(x)$ is a bit in~(1) and~(2) and an estimate of $p_{\mathcal A}(x)$ in~(3). We bound the number of classical queries on every execution. By averaging, some fixing of the random coins of $\mathcal B$ preserves this bound and achieves at least its original success probability.

\begin{enumerate}
\setlength{\itemsep}{2pt}
\setlength{\parskip}{0pt}
\item \textbf{Evaluation of partial Boolean functions.}
Fix $0<p_{\mathrm{dom}}<1$ and $0<\rho<1/2$. Let $f\colon\mathcal D_f\to\{0,1\}$, where $\Pr[X\in\mathcal D_f]\ge p_{\mathrm{dom}}$. Suppose $\mathcal A$ computes $f$ with error at most $1/3$ on every input in $\mathcal D_f$. We require $\Pr[\mathcal B(X)=f(X)\mid X\in\mathcal D_f]\ge1-\rho$.
\item \textbf{Evaluation on most inputs.}
Fix $\varepsilon,\gamma>0$. Let $f\colon\{0,1\}^N\to\{0,1\}$ and suppose $\Pr_X[|p_{\mathcal A}(X)-f(X)|\le\varepsilon]\ge1-\varepsilon$. We require $\Pr[\mathcal B(X)=f(X)]\ge 1/2+\gamma$. We assume $1/2+\gamma<1-\varepsilon$ so that $\mathcal B$ can meet this requirement even if it fails on every input on which $\mathcal A$ has error greater than $\varepsilon$.\footnote{For example, let $f(x)=x_1\land(x_2\oplus\cdots\oplus x_N)$. Always outputting $0$ meets the quantum requirement for $\varepsilon=1/4$ without any queries. When $x_1=1$, any tree of depth less than $N-1$ leaves at least one of $x_2,\ldots,x_N$ unread and succeeds with probability $1/2$. Its overall success is at most $3/4$, so $\gamma>1/4$ requires at least $N-1$ classical queries even for $T=0$.}
\item \textbf{Classical simulation.}
Fix $0<\tau,\eta<1/2$. For an arbitrary $\mathcal A$, we require $\Pr[|\mathcal B(X)-p_{\mathcal A}(X)|\le\tau]\ge 1-\eta$.
\end{enumerate}

Fix the parameters of each problem. For each instance, consider the minimum depth of a deterministic decision tree satisfying the corresponding requirement. We take the supremum of this depth over all input lengths and all instances in which $\mathcal A$ makes at most $T$ queries. Denote the resulting bounds for~(1), (2), and~(3) by $D_{\mathrm{partial}}(T)$, $D_{\mathrm{most}}(T)$, and $D_{\mathrm{sim}}(T)$, respectively. For any such bound $D(T)$, we define the \emph{separation exponent} to be $\limsup_{T\to\infty}\log(1+D(T))/\log T$.
\end{definition}

\begin{theorem}[Equivalence of the three formulations]\label[theorem]{thm:equiv}
Let $D$ and $D'$ be any two of $D_{\mathrm{partial}}$, $D_{\mathrm{most}}$, and $D_{\mathrm{sim}}$, with parameters fixed independently in the ranges of \cref{def:formulations}. There is an integer $\lambda\ge1$ depending only on these parameters such that for every $T$,
\[
 D(T)\le \lambda D'(\lambda T)
 \qquad\text{and}\qquad
 D'(T)\le \lambda D(\lambda T).
\]
In particular, all three separation exponents are equal.
\end{theorem}

\begin{proof}
We prove $(1)\Rightarrow(2)\Rightarrow(3)\Rightarrow(1)$, where each arrow transfers a classical query upper bound from left to right.

\medskip
\noindent\textbf{(1) $\Rightarrow$ (2).}
Given an instance of~(2), restrict $f$ to the inputs $x$ for which $|p_{\mathcal A}(x)-f(x)|\le\varepsilon$. On this domain, taking the majority of a constant number of independent runs of $\mathcal A$ reduces the error to at most $1/3$. Since $X$ belongs to this domain with probability at least $1-\varepsilon$, we can apply~(1) whenever $p_{\mathrm{dom}}\le1-\varepsilon$.

We run the resulting decision tree on every input, assigning arbitrary outputs to branches never reached on the restricted domain. We need not test whether the input belongs to the domain. Since the tree succeeds with probability at least $1-\rho$ conditional on $X$ belonging to the domain, its overall success probability is at least $(1-\varepsilon)(1-\rho)$. It therefore suffices that $(1-\varepsilon)(1-\rho)\ge 1/2+\gamma$.

For fixed $p_{\mathrm{dom}},\rho$, both inequalities hold for sufficiently small $\varepsilon,\gamma$. Conversely, given $\varepsilon,\gamma$, we can take $p_{\mathrm{dom}}=1-\varepsilon$ and $\rho$ sufficiently small since $1/2+\gamma<1-\varepsilon$.

\medskip
\noindent\textbf{(2) $\Rightarrow$ (3).}
We adapt the threshold argument of Aaronson and Ambainis~\cite[Theorem~7.3]{AA14}. To estimate $p_{\mathcal A}(x)$, we divide $[0,1]$ into $\ceil{1/\tau}$ equal intervals and count how many lie below $p_{\mathcal A}(x)$. For each $j$, choose a threshold $t_j$ in the interior of the $j$th interval and let $h_j(x)=\ind_{p_{\mathcal A}(x)\ge t_j}$. Since at most one interval contains $p_{\mathcal A}(x)$ in its interior, for every $x$ we have
\[
 \left|p_{\mathcal A}(x)-\frac{1}{\ceil{1/\tau}}\sum_{j=1}^{\ceil{1/\tau}} h_j(x)\right|\le\frac{1}{\ceil{1/\tau}}\le\tau.
\]
It therefore suffices to compute each $h_j(X)$ with error probability at most $\eta/\ceil{1/\tau}$. However, (2) guarantees only a constant advantage over random guessing. Repeating the algorithm on the same input need not help, since it may always fail on the same set of inputs.

We instead apply~(2) to the parity of $k$ copies of $h_j$ on independent inputs, choosing $k$ so that $(1-2\eta/\ceil{1/\tau})^k<2\gamma$. Suppose a tree of depth $r$ computes $h_j^{\oplus k}$ with probability at least $1/2+\gamma$. If every tree of depth at most $r$ had error at least $\eta/\ceil{1/\tau}$ on $h_j$, then by \cref{lem:xor} the success probability of the tree for the parity would be at most $1/2+(1-2\eta/\ceil{1/\tau})^k/2<1/2+\gamma$. Hence some tree of depth at most $r$ computes $h_j$ with error less than $\eta/\ceil{1/\tau}$.

It remains to choose $t_j$ so that $h_j^{\oplus k}$ satisfies the quantum guarantee in~(2). Comparing $p_{\mathcal A}(x)$ with $t_j$ may require high precision when the two are close. To ensure that this happens on few inputs, choose $t_j$ uniformly in the $j$th interval. Since the interval has length $1/\ceil{1/\tau}$, each fixed $x$ satisfies $|p_{\mathcal A}(x)-t_j|\le\varepsilon/(2k\ceil{1/\tau})$ with probability at most $\varepsilon/k$. By averaging, we can fix $t_j$ so that at most an $\varepsilon/k$ fraction of inputs satisfy this inequality.

On every other input, estimating $p_{\mathcal A}(x)$ to within $\varepsilon/(2k\ceil{1/\tau})$ suffices to determine $h_j(x)$. By Hoeffding's inequality, averaging a constant number of independent runs of $\mathcal A$ achieves this accuracy with probability at least $1-\varepsilon/k$.

By a union bound, with probability at least $1-\varepsilon$ all $k$ inputs satisfy $|p_{\mathcal A}(x)-t_j|>\varepsilon/(2k\ceil{1/\tau})$. For every such tuple of inputs, a second union bound over the $k$ estimates gives error probability at most $\varepsilon$ for the parity. Thus~(2) applies to $h_j^{\oplus k}$ with $O(T)$ quantum queries.

We run all $\ceil{1/\tau}$ trees on the same input $X$ and average their answers. By a union bound, all answers are correct with probability at least $1-\eta$, in which case the average is within $\tau$ of $p_{\mathcal A}(X)$.

\medskip
\noindent\textbf{(3) $\Rightarrow$ (1).}
We use the rounding argument of Aaronson and Ambainis~\cite[Theorem~7.3]{AA14}. Taking the majority of a constant number of independent runs of $\mathcal A$ reduces the error on $\mathcal D_f$ to less than $1/2-\tau$. For $x\in\mathcal D_f$, the resulting acceptance probability is less than $1/2-\tau$ if $f(x)=0$ and greater than $1/2+\tau$ if $f(x)=1$. Thus any estimate within $\tau$ of this probability rounds to $f(x)$.

Since the simulator fails with probability at most $\eta$ on a uniform input, the error conditional on $X\in\mathcal D_f$ is at most $\eta/\Pr[X\in\mathcal D_f]\le\eta/p_{\mathrm{dom}}$. For prescribed $p_{\mathrm{dom}},\rho$, it suffices to take $\eta=p_{\mathrm{dom}}\rho$. Conversely, for fixed $\eta<1/2$, we can choose $p_{\mathrm{dom}}$ close enough to $1$ and $\rho$ close enough to $1/2$ that $p_{\mathrm{dom}}\rho\ge\eta$.

\medskip
\noindent
It remains to see why we can choose the parameters of the three problems independently. Starting with any of the three bounds, we can follow the implications to reach~(2) for some admissible $\varepsilon,\gamma$. The key point is that $(2)\Rightarrow(3)$ then works for \emph{every} admissible $\tau,\eta$. Thus we obtain~(1) for any prescribed $p_{\mathrm{dom}},\rho$ by taking $\eta=p_{\mathrm{dom}}\rho$. In turn, taking $p_{\mathrm{dom}}=1-\varepsilon$ and $\rho$ sufficiently small gives~(2) for any admissible $\varepsilon,\gamma$.

Each reduction uses a constant number of decision trees for instances with quantum query bound $O(T)$. Taking suprema in both directions gives the stated inequalities. Since $\log(\lambda T)/\log T\to 1$, the separation exponents are equal.
\end{proof}

\end{document}